\documentclass[aps,onecolumn,nofootinbib,superscriptaddress,amsmath,amssymb]{revtex4-2}

\usepackage[english]{babel}
\usepackage[utf8]{inputenc}
\usepackage{amsthm}
\usepackage{placeins}
\usepackage{tikz}
\usetikzlibrary{arrows.meta,calc}
\usepackage{ulem}
\usepackage{multirow} 
\usepackage{xcolor}
\usepackage{graphicx}
\usepackage{comment}
\usepackage[T1]{fontenc}
\usepackage{orcidlink}
\hypersetup{hidelinks}

\begin{document}
\title{
Near-Critical Optically Thin Emission and Photon Returns in Schwarzschild and Reissner-Nordstr\"om Spacetimes
}

\author{Valentina González-Moya}
\email{valentina.gonzalez.m01@mail.pucv.cl}
\affiliation{Instituto de F\'\i sica, Pontificia Universidad Cat\'olica de Valpara\'\i so, Casilla 4950, Valpara\'\i so, Chile.}

\author{Ali \"Ovg\"un \orcidlink{0000-0002-9889-342X}}
\email{ali.ovgun@emu.edu.tr}
\affiliation{Physics Department, Faculty of Arts and Sciences, Eastern Mediterranean University, Famagusta, 99628 North Cyprus via Mersin 10, Turkiye.}

\author{Joel Saavedra\orcidlink{0000-0002-1430-3008}}
\email{joel.saavedra@pucv.cl}

\affiliation{Instituto de F\'\i sica, Pontificia Universidad Cat\'olica de Valpara\'\i so, Casilla 4950, Valpara\'\i so, Chile.}

\date{\today}

\begin{abstract}
We compare the convergence of photon returns and optically thin
emission in Schwarzschild and Reissner-Nordstr\"om spacetimes.
For the first return transition in extremal Reissner-Nordstr\"om,
the intensity increment for radially infalling emitters exceeds
its asymptotic value by \(82\%\) for a Gaussian emissivity of width
\(0.5M\). The finite-order correction to the separation ratio
accounts for only 3.6 percentage points of this excess.
The remainder depends on the emission profile along the rays.
For the same emissivity width, both quantities approach their
limits to within \(1\%\) by the next transition for all charges
considered. The relative convergence rates depend on the width
of the emitting region.

\end{abstract}

\maketitle

\section{Introduction}
\label{sec:introduction}

A light ray that passes close to an unstable photon orbit may wind
around a black hole several times before escaping. The azimuthal
sweep diverges logarithmically as the impact parameter approaches
its critical value, provided the photon sphere is nondegenerate.
Successive winding trajectories then accumulate exponentially near
the critical curve. The strong-deflection coefficients for
Schwarzschild and Reissner-Nordstr\"om determine the rate of this
accumulation \cite{Bozza:2002zj,Tsukamoto:2016jzh}. Corrections beyond
this leading logarithm have been investigated in both spacetimes,
including their relevance to retrolensing \cite{Iyer:2006cn,Tsukamoto:2022tmm,Tsukamoto:2022uoz}.
Finite-order effects also matter for photon-ring overlap and for
inferences about the Kerr geometry from low-order rings
\cite{Tsupko:2025hhf,Salehi:2025hqm}.

If an optically thin medium extends across the photon sphere, the
long path of a near-critical ray through the emitting region also
leads to a logarithmic enhancement of specific intensity. Its
coefficient depends on the instability of the orbit and the
radiative weight at the photon sphere
\cite{Gralla:2019xty,Johnson:2019ljv,Kocherlakota:2024hyq}.
In spherical accretion models, the brightness profile also depends
on the emission properties \cite{Kocherlakota:2022jnz,Bauer:2021atk}.
The asymptotic description need not be equally accurate for
geometry and radiation at low winding order: successive rays may
sample different parts of the emitting medium even when their
impact parameters nearly obey the geometric scaling law.

We study this question in Schwarzschild and Reissner-Nordstr\"om
for \(q=|Q|/M=0,\,0.5,\,0.9,\) and \(1\). We determine the impact
parameters \(b_n\) from the exact angular integral with the
asymptotic return condition \(\Delta\phi(b_n)=2\pi n\), where \(n\)
counts full revolutions. This sequence provides a common basis for
comparing the convergence of the separation ratio and the gain in
specific intensity. To isolate the effect of emitter motion, we
use the same spherical emissivity for static emitters and emitters
in radial free fall from rest at infinity, following the type of
comparison made in Refs.~\cite{Narayan:2019imo,Gao:2023mjb}.
We also examine the intensity on both sides of the critical curve
and illustrate the effect of charge and emitter motion on the
near-critical annulus.

\section{Null Geodesics and Strong Deflection}
\label{sec:null_geodesics}

We work in geometrized units, \(G=c=1\), and consider the
Reissner-Nordstr\"om metric
\begin{equation}
    ds^2=-f(r)\,dt^2+\frac{dr^2}{f(r)}
         +r^2\left(d\theta^2+\sin^2\theta\,d\phi^2\right),
    \qquad
    f(r)=1-\frac{2M}{r}+\frac{Q^2}{r^2}.
    \label{eq:rn_metric}
\end{equation}
The dimensionless charge is \(q=|Q|/M\). We restrict the analysis to
\(0\leq q\leq1\), for which the outer horizon is
\(r_+=M(1+\sqrt{1-q^2})\). The case \(q=0\) recovers Schwarzschild.

By spherical symmetry, each null geodesic can be placed in the
equatorial plane. Its conserved energy and angular momentum are
\(E=f(r)\dot t\) and \(L=r^2\dot\phi\), where an overdot denotes
differentiation with respect to an affine parameter. Choosing the
orientation of \(\phi\) so that \(L\geq0\), we define the impact
parameter \(b=L/E\). The null condition then gives
\begin{equation}
    \dot r^{\,2}=E^2F(r,b),
    \qquad
    F(r,b)=1-\frac{b^2f(r)}{r^2},
    \qquad
    \left|\frac{d\phi}{dr}\right|
        =\frac{b}{r^2\sqrt{F(r,b)}}.
    \label{eq:null_radial}
\end{equation}
The outer circular photon orbit occurs at the maximum of \(f(r)/r^2\).
Its radius \(r_{\rm ph}\) and critical impact parameter \(b_c\)
satisfy \(F(r_{\rm ph},b_c)=\partial_rF(r_{\rm ph},b_c)=0\). The
photon-sphere condition becomes
\(r_{\rm ph}^2-3Mr_{\rm ph}+2Q^2=0\), with outer root
\begin{equation}
    R\equiv\frac{r_{\rm ph}}{M}
      =\frac{3+\sqrt{9-8q^2}}{2},
    \qquad
    f_{\rm ph}\equiv f(r_{\rm ph})=\frac{R-1}{2R},
    \qquad
    b_c=\frac{r_{\rm ph}}{\sqrt{f_{\rm ph}}}.
    \label{eq:critical_scales}
\end{equation}
The maximum is nondegenerate throughout the black-hole range,
including \(q=1\). An incident ray with \(b<b_c\) crosses the outer
horizon, whereas a ray with \(b>b_c\) turns at \(r_0>r_{\rm ph}\)
and escapes to infinity. The turning point obeys
\(b=r_0/\sqrt{f(r_0)}\). As \(q\) increases from zero to unity,
\(r_{\rm ph}\) decreases from \(3M\) to \(2M\), and \(b_c\) decreases
from \(3\sqrt{3}M\) to \(4M\).

For a scattering ray with both endpoints at infinity, the incoming
and outgoing legs contribute equally to the total azimuthal sweep.
The sweep and the bending angle are
\begin{equation}
    \Delta\phi(b)
      =2\int_{r_0}^{\infty}
          \frac{b\,dr}{r^2\sqrt{F(r,b)}},
    \qquad
    \alpha(b)=\Delta\phi(b)-\pi.
    \label{eq:exact_scattering_angle}
\end{equation}
With \(u=r_0/r\), \(\mu=M/r_0\), and \(\nu=Q^2/r_0^2\), the sweep
takes the dimensionless form
\begin{equation}
    \Delta\phi(r_0)
       =2\int_0^1
         \frac{du}{\sqrt{1-u^2-2\mu(1-u^3)+\nu(1-u^4)}}.
    \label{eq:angle_u}
\end{equation}
The substitution \(u=1-z^2\) removes the integrable square-root
singularity at the turning point and gives
\begin{equation}
    \Delta\phi(r_0)
      =4\int_0^1
       \frac{dz}{
       \sqrt{2\delta+(-1+6\mu-6\nu)z^2
                    +(-2\mu+4\nu)z^4-\nu z^6}},
    \qquad
    \delta=1-3\mu+2\nu .
    \label{eq:regularized_scattering_angle}
\end{equation}
For \(r_0>r_{\rm ph}\), the integrand is regular at \(z=0\).
We use this expression to compute the return trajectories.

The divergence of \(\Delta\phi\) comes from the region near the
photon sphere. With \(x=r/M\), \(y=x-R\), and \(\epsilon=b/b_c-1\),
the radial function becomes
\begin{equation}
    F(r,b)=\kappa y^2-2\epsilon
      +O\!\left(y^3,\epsilon y^2,\epsilon^2\right),
    \qquad
    \kappa=\frac{2(2R-3)}{R^2(R-1)}.
    \label{eq:critical_radial_expansion}
\end{equation}
For \(\epsilon>0\), the outer turning point satisfies
\((r_0-r_{\rm ph})/M=\sqrt{2\epsilon/\kappa}+O(\epsilon)\).
Writing \(B_c=b_c/M\), the leading contribution from the two legs
in a fixed neighborhood \(y\leq Y\) of the photon sphere is
\begin{equation}
    \frac{2B_c}{R^2}
      \int_{\sqrt{2\epsilon/\kappa}}^Y
      \frac{dy}{\sqrt{\kappa y^2-2\epsilon}}
      =-\frac{B_c}{R^2\sqrt{\kappa}}\ln\epsilon+O(1).
    \label{eq:angular_log_integral}
\end{equation}
Including the regular part of the scattering integral yields the
strong-deflection expansion \cite{Bozza:2002zj,Tsukamoto:2016jzh}
\begin{equation}
    \alpha(b)=-\bar a\ln\epsilon+\bar b+o(1),
    \qquad
    \bar a=\frac{B_c}{R^2\sqrt{\kappa}}
          =\sqrt{\frac{R}{2R-3}}.
    \label{eq:strong_deflection}
\end{equation}
The coefficient \(\bar a\) depends on the local geometry at the
photon sphere, but \(\bar b\) also depends on the rest of the
trajectory. In the convention
\(\alpha=\Delta\phi-\pi\), the Reissner-Nordstr\"om result is
\begin{equation}
    \bar b=\bar a\ln\!\left[
        \frac{8(3R-4q^2)^3
        \left(2\sqrt{R-q^2}-\sqrt{3R-4q^2}\right)^2}
        {R^2(R-q^2)^2}
        \right]-\pi
    \label{eq:strong_deflection_constant}
\end{equation}
\cite{Tsukamoto:2016jzh}. In Schwarzschild,
\(\bar a=1\) and \(\bar b=\ln[216(7-4\sqrt{3})]-\pi\).
In extremal Reissner-Nordstr\"om, \(\bar a=\sqrt{2}\) and
\(\bar b=2\sqrt{2}\ln(8-4\sqrt{2})-\pi\).

A ray emitted inward from a static source at \(r_s>r_{\rm ph}\)
can return to the same spatial position after completing one or
more revolutions. If its outer turning point lies at \(r_0<r_s\),
the return condition is
\begin{equation}
    \Delta\phi_{\rm ret}(b;r_s)
      =2\int_{r_0}^{r_s}\frac{b\,dr}{r^2\sqrt{F(r,b)}},
    \qquad
    \Delta\phi_{\rm ret}(b_n;r_s)=2\pi n,
    \quad n=1,2,\ldots .
    \label{eq:finite_return_sweep}
\end{equation}
In the limit \(r_s\to\infty\), this becomes
\(\Delta\phi(b_n)=2\pi n\), or \(\alpha(b_n)=(2n-1)\pi\).
We solve this condition using Eq.~\eqref{eq:regularized_scattering_angle}
to obtain the impact parameters \(b_n\). The strong-deflection
expansion provides the corresponding large-\(n\) benchmark,
\begin{equation}
    \epsilon_n\equiv\frac{b_n}{b_c}-1
      =\exp\!\left[\frac{\bar b-(2n-1)\pi}{\bar a}\right]
        [1+o(1)],
    \qquad
    \lim_{n\to\infty}\frac{\epsilon_{n+1}}{\epsilon_n}
      =\exp\!\left(-\frac{2\pi}{\bar a}\right).
    \label{eq:asymptotic_returns}
\end{equation}
The radial expansion also controls the path length through the
emitting region and hence the enhancement of specific intensity.
\section{Optically Thin Radiative Transfer}
\label{sec:radiative_transfer}

The emitting medium is stationary and spherically symmetric, with
negligible backreaction on the metric in Eq.~\eqref{eq:rn_metric}.
Its specific emissivity \(j_{\nu_e}(r)\) is isotropic in the emitter
frame. We neglect absorption and scattering, with zero incident
intensity at the far endpoint of each ray. For a static
observer at infinity, the observed and emitted frequencies are
\(\nu_o=E\) and \(\nu_e=-k_\mu u_e^\mu\), where \(k^\mu\) is the
future-directed photon wave vector and \(u_e^\mu\) is the emitter
four-velocity. With \(g=\nu_o/\nu_e\), the invariant transfer
equation gives \cite{Younsi:2012ha,Kocherlakota:2024hyq}
\begin{equation}
    I_{\nu_o}(b)
      =\int_{\gamma(b)} g^3 j_{\nu_o/g}(r)\,d\ell_e,
    \qquad
    d\ell_e=\nu_e\,|d\lambda|,
    \label{eq:formal_transfer}
\end{equation}
where \(d\ell_e\) is the path-length element in the emitter frame and
\(\lambda\) is the affine parameter associated with \(k^\mu\).
Using the radial equation in Eq.~\eqref{eq:null_radial}, we obtain
\begin{equation}
    I_{\nu_o}(b)
      =\int_{\gamma(b)}
       \frac{g^2 j_{\nu_o/g}(r)}{\sqrt{F(r,b)}}\,|dr|.
    \label{eq:radial_transfer}
\end{equation}
The numerator contains the radiative weight; the denominator
accounts for the long path near the critical orbit.

For static emitters, \(u_e^\mu=(f^{-1/2},0,0,0)\), so
\(g_{\rm st}=\sqrt{f}\). For neutral emitters in radial geodesic
free fall from rest at infinity, the four-velocity is
\begin{equation}
    u_e^\mu=\left(f^{-1},-\sqrt{1-f},0,0\right).
\end{equation}
On a radial leg with \(k^r=\zeta E\sqrt{F}\), its contraction with the
photon wave vector yields
\begin{equation}
    g_{{\rm ff},\zeta}(r,b)
      =\frac{f(r)}
       {1+\zeta\sqrt{1-f(r)}\sqrt{F(r,b)}},
    \qquad
    \zeta=\operatorname{sgn}(k^r).
    \label{eq:freefall_redshift}
\end{equation}
Here \(\zeta=+1\) refers to future-directed outward propagation.
A ray with \(b<b_c\), traced backward from the observer, reaches
the horizon and samples only the outward leg. For \(b>b_c\), the
ray samples both legs of the scattering trajectory. Accordingly,
\begin{align}
    I_{\nu_o}^{\rm cap}(b)
      &=\int_{r_+}^{\infty}
        \frac{g_+^2j_{\nu_o/g_+}(r)}{\sqrt{F(r,b)}}\,dr,
        && b<b_c,
        \label{eq:intensity_capture}\\
    I_{\nu_o}^{\rm sca}(b)
      &=\int_{r_0}^{\infty}
        \frac{g_+^2j_{\nu_o/g_+}(r)+g_-^2j_{\nu_o/g_-}(r)}
             {\sqrt{F(r,b)}}\,dr,
        && b>b_c.
        \label{eq:intensity_scattering}
\end{align}
Static emitters have \(g_+=g_-\), whereas radial free fall weights
the two legs differently through Eq.~\eqref{eq:freefall_redshift}.

We isolate the effect of the velocity field by prescribing the same
comoving Gaussian emissivity in both models. Using
\(x=r/M\), \(x_+=r_+/M\), and \(R=r_{\rm ph}/M\), we set
\begin{equation}
    j_{\nu_e}(r)
      =j_0 W(x;q)
       \exp\!\left[-\frac{(x-R)^2}{2(\sigma/M)^2}\right],
    \qquad
    \sigma=0.5M,
    \label{eq:gaussian_emissivity}
\end{equation}
and take \(j_{\nu_e}\) to be frequency independent over the relevant
comoving frequency range. The inner taper is
\begin{equation}
    W(x;q)=
    \begin{cases}
        0, & x\leq x_++0.1,\\
        3s^2-2s^3, & x_++0.1<x<x_++0.3,\\
        1, & x\geq x_++0.3,
    \end{cases}
    \qquad
    s=\frac{x-x_+-0.1}{0.2}.
    \label{eq:emissivity_taper}
\end{equation}
For each charge, the profile is centered on the corresponding
photon sphere with peak emissivity \(j_{\nu_e}(r_{\rm ph})=j_0\).
We normalize the specific intensity as
\(\mathcal I=I_{\nu_o}/(j_0M)\).

We evaluate Eqs.~\eqref{eq:intensity_capture}
and~\eqref{eq:intensity_scattering} by adaptive quadrature. For
scattering, the substitution \(x=x_0+z^2\), with \(x_0=r_0/M\),
removes the integrable singularity at the turning point. For
capture, we split the quadrature at the photon sphere and resolve
the near-critical region using the scale
\(\sqrt{2|\epsilon|/\kappa}\). The outer integration boundary for the intensity is \(r=12M\).
We use double precision and adaptive Gauss-Legendre quadrature with
8- and 16-node estimates and absolute tolerance \(2\times10^{-12}\).
The turning-point offset \(d=r_0/M-R\) is obtained by 65 bisection
steps in \(\ln d\in[-70,0]\); in the angular integral we evaluate
\(\delta=d(2R-3+d)/(R+d)^2\) directly. To avoid subtracting nearly
identical impact parameters, we compute \(\epsilon=U/(1+\sqrt{1+U})\),
where
\begin{equation*}
    U=\frac{d^2(x_0^2+2Rx_0+3R^2-B_c^2)}{B_c^2x_0^2 f(Mx_0)}.
\end{equation*}
For the sixth Schwarzschild return this gives
\(\epsilon_6\simeq6.57722\times10^{-16}\). The angular residuals are
below \(1.5\times10^{-14}\) radians for the 24 returns. Moving the
intensity boundary to \(14M\) and reducing the quadrature tolerance
by a factor of ten reproduces the reported increments.

Near the photon sphere, \(F\to0\), and the frequency shifts approach
\(\sqrt{f_{\rm ph}}\) and \(f_{\rm ph}\) for static and infalling
emitters, respectively. A captured ray crosses the emitting
neighborhood once, sampling both sides of \(r_{\rm ph}\); a scattered
ray samples its exterior twice, with a turning point at
\(x_0-R\simeq\sqrt{2\epsilon/\kappa}\). The two integrals yield the
same coefficient of \(-\ln|\epsilon|\) for each velocity field.
With the normalization in Eq.~\eqref{eq:gaussian_emissivity},
\begin{align}
    \mathcal I_{\rm cap,sca}(b)
      &= -A\ln|\epsilon|+C_{\rm cap,sca}+o(1),
      \label{eq:critical_intensity}\\
    A_{\rm st}
      &=\frac{f_{\rm ph}}{\sqrt{\kappa}},
    \qquad
    A_{\rm ff}
      =\frac{f_{\rm ph}^{2}}{\sqrt{\kappa}}.
      \label{eq:intensity_slopes}
\end{align}
The common logarithmic slope and possibly different finite offsets
agree with Eq.~(D.3) of Kocherlakota et al.~\cite{Kocherlakota:2024hyq}.
We use their asymptotic scaling to quantify corrections at finite
winding order.

We now evaluate the scattering profile on the return sequence
defined by Eq.~\eqref{eq:asymptotic_returns}. Since
\(\ln(\epsilon_{n+1}/\epsilon_n)\to-2\pi/\bar a\), the limiting
specific-intensity increment per full winding is
\begin{equation}
    \Delta_\infty\mathcal I
      \equiv\lim_{n\to\infty}
      \left[\mathcal I(b_{n+1})-\mathcal I(b_n)\right]
      =\frac{2\pi A}{\bar a}.
    \label{eq:intensity_winding_limit}
\end{equation}
Using \(1/(\bar a\sqrt{\kappa})=R\sqrt{f_{\rm ph}}\), we obtain
\begin{equation}
    \Delta_\infty\mathcal I_{\rm st}=2\pi R f_{\rm ph}^{3/2},
    \qquad
    \Delta_\infty\mathcal I_{\rm ff}=2\pi R f_{\rm ph}^{5/2}.
    \label{eq:model_winding_limits}
\end{equation}
These are limits for the intensity along individual rays, rather
than for the flux of resolved subrings.

We map the intensity onto the observer's screen using
\(b=\sqrt{X^2+Y^2}\). Within annuli of width \(0.025M\), we compute
area-weighted averages, splitting the integral at \(b_c\) if the
annulus crosses the critical curve. All images share the same
spatial extent and linear intensity scale.

\section{Results}
\label{sec:results}

We begin with the intensity slopes for the four charges, using the
common emissivity in Eq.~\eqref{eq:gaussian_emissivity}.

\label{sec:results_slopes}

\begin{figure}[!htbp]
    \centering
    \includegraphics[width=.91\textwidth]{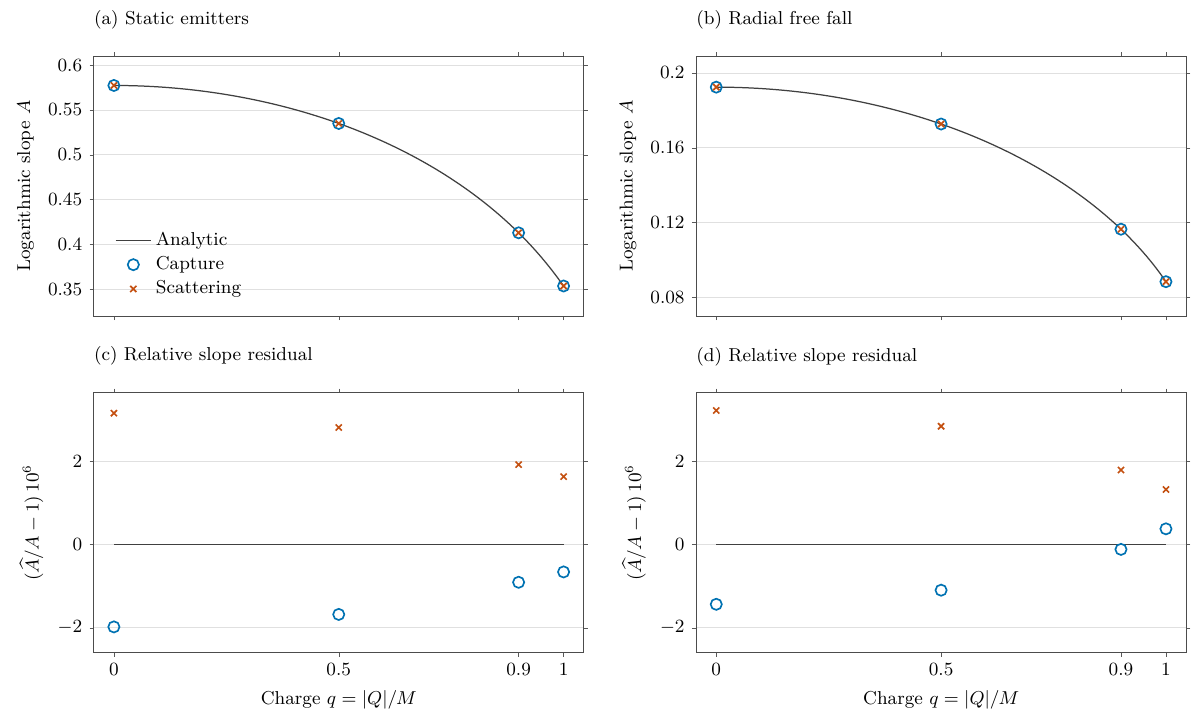}
    \caption{Logarithmic intensity slopes across the critical curve
    for static emitters and emitters in radial free fall. Panels
    (a) and (b) show the analytic slopes \(A\) and the numerical
    estimates \(\widehat A_{\pm}\) on the capture and scattering
    branches. Panels (c) and (d) show the signed relative residuals
    \(10^6(\widehat A_{\pm}/A-1)\). The slopes are estimated over
    \(10^{-8}\leq|\epsilon|\leq10^{-7}\).}
    \label{fig:critical_slopes}
\end{figure}

We estimate the logarithmic slope on either side of the critical
curve from a finite difference in \(\ln|\epsilon|\). With
\(\eta=|\epsilon|\), the estimator is
\begin{equation}
    \widehat A_{\pm}
      =\frac{
        \mathcal I_{\pm}(\eta=10^{-8})
        -\mathcal I_{\pm}(\eta=10^{-7})
      }{\ln 10},
    \label{eq:numerical_slope_estimate}
\end{equation}
where the minus and plus signs denote capture and scattering,
respectively. Figure~\ref{fig:critical_slopes} compares these estimates
with the analytic slopes in Eq.~\eqref{eq:intensity_slopes}.

The slopes decrease with charge, from \(0.577\) to \(0.354\) for
static emission and from \(0.192\) to \(0.088\) for free fall.
The numerical estimates agree with the analytic slopes on both
sides of the curve. Moving the finite-difference interval from
\(10^{-7}\leq|\epsilon|\leq10^{-6}\) to
\(10^{-8}\leq|\epsilon|\leq10^{-7}\) reduces the maximum relative
error from \(3.1\times10^{-5}\) to \(3.3\times10^{-6}\).

Equal slopes do not imply equal intensities. In the static
Schwarzschild case at \(|\epsilon|=10^{-8}\), the scattering branch
is brighter than the capture branch by about \(0.80\) in our
normalization, consistent with the distinct finite terms
\(C_{\rm cap}\) and \(C_{\rm sca}\) in Eq.~\eqref{eq:critical_intensity}.

\label{sec:results_return_convergence}

We now examine the sequence of returns \(n=1,\ldots,6\) obtained
from \(\Delta\phi(b_n)=2\pi n\) using Eq.~\eqref{eq:regularized_scattering_angle}.
Evaluating \(\mathcal I\) at the same impact parameters allows a
comparison of the geometric separation and the intensity gained
in each transition \(n\to n+1\),
\begin{equation}
    \rho_n=\frac{\epsilon_{n+1}}{\epsilon_n},
    \qquad
    \Delta_n\mathcal I=\mathcal I(b_{n+1})-\mathcal I(b_n),
    \qquad
    \epsilon_n=\frac{b_n}{b_c}-1.
    \label{eq:return_convergence_diagnostics}
\end{equation}
We compare these quantities with \(\rho_\infty=\exp(-2\pi/\bar a)\)
and \(\Delta_\infty\mathcal I=2\pi A/\bar a\), using
Eq.~\eqref{eq:model_winding_limits} for the two velocity fields.
Writing \(\mathcal R_n=\mathcal I(b_n)+A\ln\epsilon_n\), we obtain
an exact decomposition of the intensity correction,
\begin{equation}
    \frac{\Delta_n\mathcal I}{\Delta_\infty\mathcal I}-1
    =-\frac{\bar a}{2\pi}\ln\!\left(\frac{\rho_n}{\rho_\infty}\right)
    +\frac{\mathcal R_{n+1}-\mathcal R_n}{\Delta_\infty\mathcal I}.
    \label{eq:intensity_correction_decomposition}
\end{equation}
The first term measures the effect of the geometric correction
through the leading logarithm. The second measures the variation
of the regular part of the intensity profile between the two rays.

\begin{table}[t]
    \centering
    \caption{Asymptotic separation ratio and specific-intensity
    increments per full winding. Intensities are normalized by
    \(j_0 M\).}
    \label{tab:return_limits}
    \begin{tabular}{cccc}
        \hline
        \(q\) & \(\rho_\infty\)
              & \(\Delta_\infty\mathcal I_{\rm st}\)
              & \(\Delta_\infty\mathcal I_{\rm ff}\) \\
        \hline
        0   & 0.00186744 & 3.627599 & 1.209200 \\
        0.5 & 0.00228162 & 3.254053 & 1.050654 \\
        0.9 & 0.00536917 & 2.158377 & 0.608693 \\
        1   & 0.01176198 & 1.570796 & 0.392699 \\
        \hline
    \end{tabular}
\end{table}

As the charge increases, successive impact parameters contract
less strongly toward \(b_c\), even though the intensity gained per
winding decreases (Table~\ref{tab:return_limits}).

\begin{figure}[!htbp]
    \centering
    \includegraphics[width=.91\textwidth]{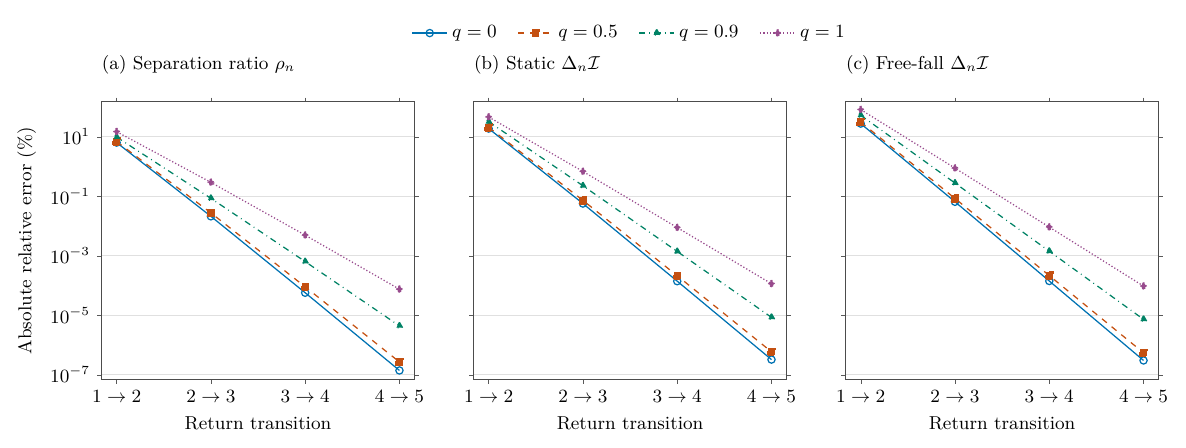}
    \caption{Convergence along exact return trajectories for
    \(q=0,\,0.5,\,0.9,\) and \(1\). The panels show the absolute
    relative error, in percent, of (a) the separation ratio
    \(\rho_n\), (b) the static intensity increment
    \(\Delta_n\mathcal I_{\rm st}\), and (c) the free-fall intensity
    increment \(\Delta_n\mathcal I_{\rm ff}\). Each error is measured
    relative to the corresponding asymptotic value in
    Table~\ref{tab:return_limits}. Each transition adds one full
    winding. The plotted transitions run from \(1\to2\) through
    \(4\to5\).}
    \label{fig:return_convergence}
\end{figure}

Figure~\ref{fig:return_convergence} shows that charge amplifies the
finite-order corrections. In the first transition, \(1\to2\), the
separation ratio lies below its limit by \(6.40\%\) in Schwarzschild
and \(14.90\%\) at extremality. The excess in the static intensity
increment rises from \(18.93\%\) to \(46.27\%\), and that in free
fall from \(27.79\%\) to \(82.19\%\). At extremality, the first term in Eq.~\eqref{eq:intensity_correction_decomposition}
contributes 3.6 percentage points to the free-fall excess of
\(82.2\%\); the remaining 78.6 come from the regular part of the
intensity profile. The first ray turns \(0.725M\) outside the
emissivity maximum, whereas the second turns only \(0.057M\)
away. The two rays therefore sample different radiative weights.

For the adopted width \(\sigma=0.5M\), the maximum errors in the
\(2\to3\) transition are \(0.294\%\) in the separation ratio and
\(0.683\%\) and \(0.885\%\) in the static and free-fall increments,
respectively. They fall below \(0.01\%\) in the next transition.
At extremality, reducing the width to \(\sigma=0.25M\) raises the
\(2\to3\) intensity errors to \(1.99\%\) and \(2.35\%\) for static
and infalling emitters. For \(\sigma=M\), the static error falls
to \(0.118\%\), below the geometric error of \(0.294\%\).
For \(\sigma=0.1M\), the first free-fall increment is instead
\(31.2\%\) below its limit. The geometrical sequence is unchanged
in all three cases, so there is no universal ordering of the
convergence rates.

\label{sec:ring_images}

\begin{figure}[!htbp]
    \centering
    \includegraphics[width=.70\textwidth]{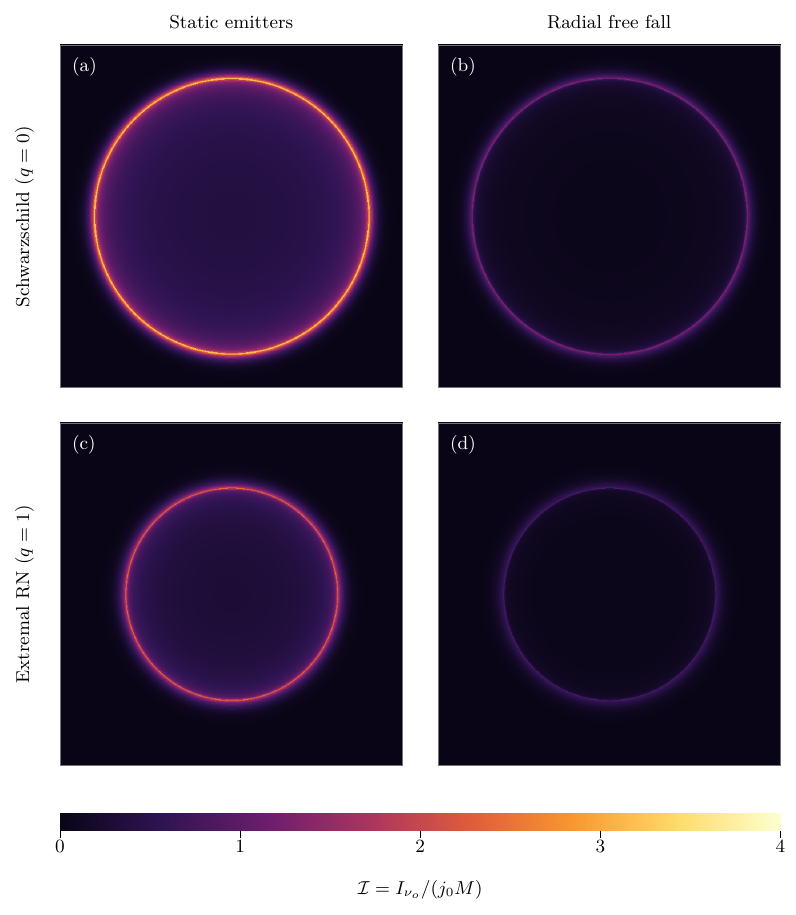}
    \caption{Synthetic specific-intensity images in Schwarzschild
    (top) and extremal Reissner-Nordstr\"om (bottom) for static
    emitters (left) and radial free fall (right). Each panel covers
    \(-6.5\leq X/M,Y/M\leq6.5\). Intensities are averaged in annuli
    of width \(0.025M\) and displayed on a common linear scale.}
    \label{fig:ring_comparison}
\end{figure}

The screen images in Fig.~\ref{fig:ring_comparison} show a smaller
annulus in extremal Reissner-Nordstr\"om than in Schwarzschild,
reflecting the decrease in \(b_c\) from \(3\sqrt{3}M\) to \(4M\)
at fixed mass. In both spacetimes, free fall dims the annulus and
the central region without moving the critical curve. This agrees
with the smaller logarithmic slope for infalling emitters in
Fig.~\ref{fig:critical_slopes}. The displayed peak is an average
over a finite annular width.

\FloatBarrier
\section{Final remarks}
\label{sec:final_remark}

The convergence of the return sequence does not determine the
convergence of the intensity increments. Our separation ratio
approaches the square of the half-orbit contraction factor used
in photon-ring studies \cite{Johnson:2019ljv,Kocherlakota:2024hyq}.
Equation~\eqref{eq:intensity_correction_decomposition} shows why
this geometric scaling alone cannot predict the intensity
increment at finite winding order.

The annulus in our synthetic images distinguishes the roles of
charge and emitter motion. On the circular photon orbit, the
radial component of photon momentum vanishes. Nevertheless, the
transverse Doppler effect reduces the observed frequency at fixed
emitted frequency for the infalling medium. This gives
\(A_{\rm ff}/A_{\rm st}=f_{\rm ph}\) for a flat comoving spectrum.
The observed intensity at finite resolution also depends on the
regular contribution to the profile.

The intensity comparisons assume a prescribed emissivity and no
absorption. The comoving spectrum may alter the relative brightness
of static and infalling emission, while finite opacity can limit
the logarithmic enhancement. To connect the per-ray increments to
observed fluxes requires a model of the source morphology and
knowledge of the angular resolution.

\paragraph{Data availability.} No observational data were used.
The numerical results follow from the equations and parameters
specified in the text.

\makeatletter
\let\auto@bib@innerbib\@empty
\makeatother

\end{document}